\documentclass{IEEE_lsens}
\usepackage[noadjust]{cite}
\usepackage[T1]{fontenc}
\usepackage[cmintegrals]{newtxmath}
\usepackage{amsmath}
\usepackage{graphicx}
\usepackage{array}
\usepackage{booktabs}
\usepackage{url}
\usepackage{balance}
\usepackage{hyperref}
\usepackage{wrapfig}
\hypersetup{colorlinks=true,linkcolor=black,citecolor=black,urlcolor=black,
  pdftitle={Feature-Based Knowledge Distillation for Lightweight Vibration Sensing and Bearing Anomaly Detection},
  pdfauthor={Po-Heng Chou, Wei-Lung Mao, Cheng-Hsu Tsai, Po-Cheng Chuang}}
\begin{document}
\markboth{Vol.~X, No.~X, XXX~2026}{0000000}
\IEEELSENSarticlesubject{Sensor Applications}
\title{Feature-Based Knowledge Distillation for Lightweight Vibration Sensing and Bearing Anomaly Detection}
\author{\IEEEauthorblockN{Po-Heng Chou\IEEEauthorrefmark{1}\IEEEauthorieeemembermark{1}, Wei-Lung Mao\IEEEauthorrefmark{2}, Cheng-Hsu Tsai\IEEEauthorrefmark{2}, and Po-Cheng Chuang\IEEEauthorrefmark{2}}
\IEEEauthorblockA{\IEEEauthorrefmark{1}Research Center for Information Technology Innovation (CITI), Academia Sinica (AS), Taipei 11529, Taiwan\\
\IEEEauthorrefmark{2}Department of Electrical Engineering, National Yunlin University of Science and Technology (NYUST), Yunlin 64002, Taiwan\\
\IEEEauthorieeemembermark{1}Member, IEEE}
\thanks{Corresponding author: Po-Heng Chou (e-mail: d00942015@ntu.edu.tw).}}
\IEEELSENSmanuscriptreceived{Manuscript received XXX XX, 2026; revised XXX XX, 2026; accepted XXX XX, 2026.}

\IEEEtitleabstractindextext{%
\begin{abstract}
\begin{wrapfigure}{r}{0.7\textwidth}
    \centering
    \vspace{-20pt}
    \includegraphics[width=\linewidth]{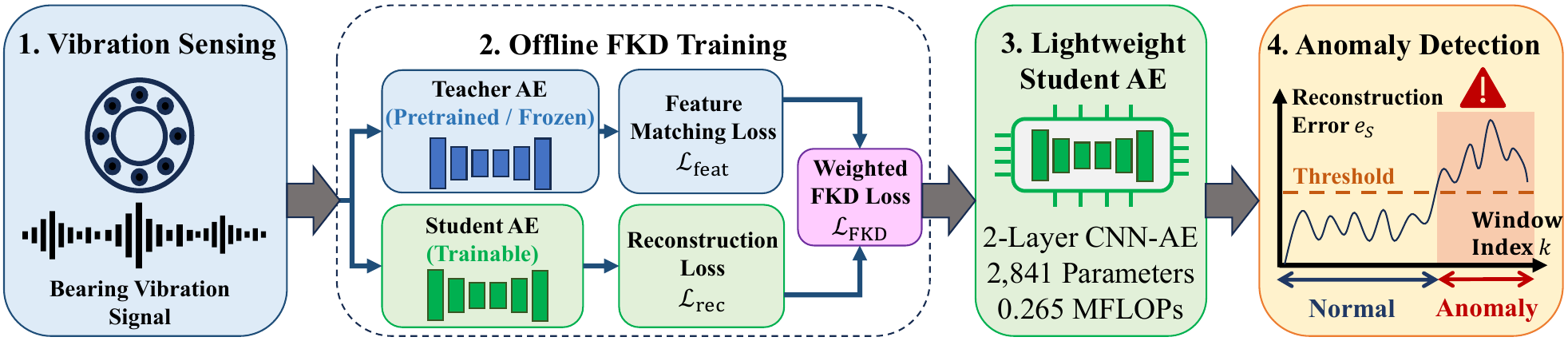}
    \vspace{-20pt}
\end{wrapfigure}
Lightweight vibration monitoring requires compact models capable
of detecting bearing anomalies with limited computational resources.
This letter evaluates feature-based knowledge distillation (FKD) for
training a lightweight autoencoder (AE) with vibration reconstruction
and intermediate-feature supervision. A two-layer student AE is
assessed using two bearing-disjoint partitions of the PRONOSTIA
dataset, matched training budgets, and three teacher architectures.
Across three student random seeds, the convolutional teacher-guided
student achieves 79.34\% accuracy and an F1 score of 55.06\% on Fold A,
compared with 77.87\% and 50.63\% without FKD. On Fold B,
the corresponding results are 95.76\% accuracy and 93.59\%
F1 score, versus 90.03\% and 82.15\% without FKD.
The student requires only 2,841 parameters and
approximately 0.265 MFLOPs per input window.
The benefits of FKD depend on the test bearing,
teacher architecture, and detection metric.
\end{abstract}
\vspace{-0.1in}
\begin{IEEEkeywords}
Vibration sensing, bearing anomaly detection,
feature-based knowledge distillation, autoencoder,
lightweight condition monitoring.
\vspace{-0.2in}
\end{IEEEkeywords}}
\maketitle

\section{Introduction}
\label{sec:introduction}
\vspace{-0.1in}
Rolling bearings are essential components of rotating
machinery. Their degradation can alter vibration
characteristics and lead to unexpected failures.
Vibration-based condition monitoring has therefore
received considerable attention for early anomaly
detection and predictive maintenance.
Deep learning methods can automatically extract
informative representations from vibration signals,
offering an alternative to conventional handcrafted
features~\cite{Zhang2020Review}.
Continuous wavelet transform (CWT)-based time-frequency localization has also been
studied for bearing vibration sensing~\cite{Chou2026CWT}.
However, the computational complexity of deep learning
models can limit deployment in resource-constrained
monitoring systems.

Autoencoder (AE)-based anomaly detection provides
an attractive solution when representative fault
samples are limited. An AE learns to reconstruct
normal vibration signals and identifies potential
anomalies through elevated reconstruction errors~\cite{Hinton2006Autoencoder}.
Recent studies have investigated AE-based bearing
fault diagnosis and anomaly detection
~\cite{Liu2023DSAE,Lu2025CMAE}.
Nevertheless, reducing AE depth and model size may
limit its representation capability, resulting in
a trade-off between detection performance and
computational efficiency.

Moreover, reconstruction-error detection is inherently sensitive
to the selected anomaly threshold. A compact model may yield a useful
ordering of normal and abnormal windows without providing robust
binary decisions at a threshold calibrated only from healthy data.
Thus, evaluating only classification accuracy can mask differences
in anomaly ranking and missed-detection rates.

Knowledge distillation (KD) transfers learned
knowledge from a larger teacher network to a
compact student model~\cite{Hinton2015KD}.
Feature-based knowledge distillation (FKD) further transfers
intermediate representations to improve student
learning~\cite{Romero2015FitNets}.
Recent studies have explored KD for lightweight
sensing, machine health prognosis, and bearing
fault diagnosis
~\cite{Mao2024MECKD,Cao2024OnlineKD,Zhong2024MultiassistantKD}.
However, the effectiveness of FKD for
reconstruction-based bearing anomaly detection
remains insufficiently characterized,
particularly regarding teacher architecture,
anomaly-score calibration, and student-model
complexity.

Although teacher models are used only during offline learning,
feature-level supervision is not necessarily equally effective for
different teacher architectures. Differences in feature magnitude,
representation compatibility, and optimization conditions may lead
to substantial variation in downstream detection behavior. Fair
comparison therefore requires a fixed student design and consistent
training and evaluation procedures.

Motivated by these considerations, this letter
investigates an FKD-assisted lightweight AE
framework for vibration-based bearing anomaly
detection. A pretrained teacher AE guides a
compact student AE through intermediate-feature
matching during offline training.
Only the student model is retained for inference,
where reconstruction errors are used to detect
anomalies.

The main contributions of this controlled evaluation are summarized as follows:
\vspace{-0.2in}
\begin{itemize}
\item We examine reconstruction-based vibration anomaly monitoring using a compact AE trained with temporally averaged feature distillation.
\item We compare three teacher architectures against the same student under matched training budgets and bearing-disjoint evaluation.
\item We evaluate threshold-dependent detection, threshold-independent ranking, and computational complexity under bearing-disjoint testing.
\end{itemize}

\section{Proposed FKD-Based Vibration Monitoring}
\label{sec:method}

\begin{figure}[t]
    \centering
    \includegraphics[width=\columnwidth]
    {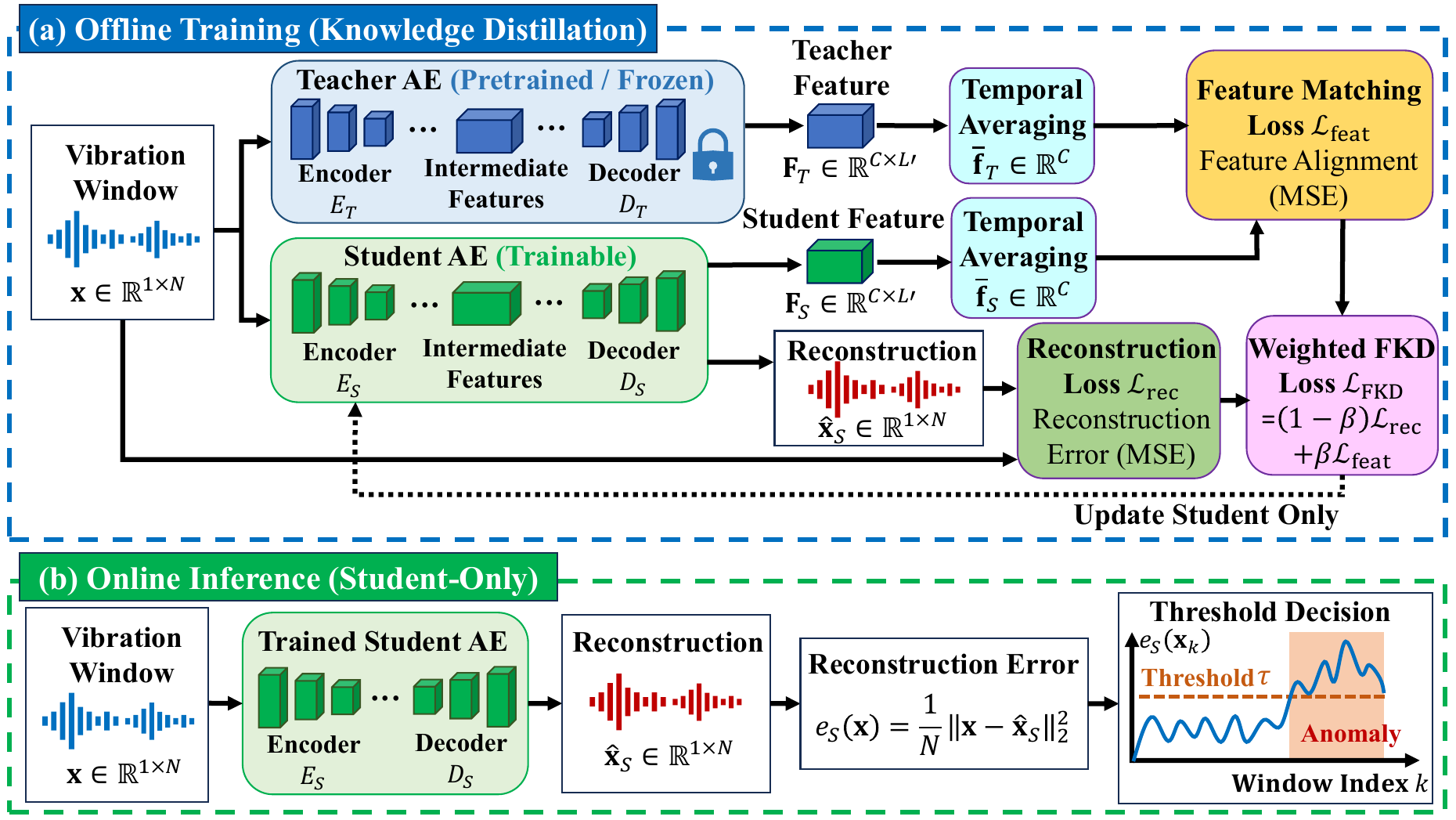}
    \caption{FKD-based vibration anomaly detection framework.
(a) Offline teacher--student training with temporal feature
averaging and reconstruction supervision.
(b) Student-only inference with threshold-based anomaly detection.}
    \label{fig:pipeline}
\vspace{-0.1in}
\end{figure}

As shown in Fig.~\ref{fig:pipeline}, the framework comprises offline
teacher--student training and student-only inference. A pretrained
teacher AE guides a compact student AE using intermediate
features from healthy vibration windows. During deployment, the student
alone reconstructs the vibration input and produces an anomaly score.

The teacher and student share the vibration-window input. Teacher
parameters remain fixed after pretraining, whereas the student learns
both to recover the healthy input signal and to approximate selected
teacher features. The weighted learning objective is evaluated only
during student training. Consequently, model deployment does not
require teacher execution, teacher feature extraction, or feature-loss
computation. This separation is important for a sensing node with
limited inference resources.

\subsection{Vibration Reconstruction and Anomaly Scoring}
\label{subsec:anomaly_scoring}
Let $\mathbf{x}\in\mathbb{R}^{N}$ denote a vibration window of
$N$ acceleration samples acquired at sampling frequency $f_s$.
Consecutive windows are indexed by $k$, so $\mathbf{x}_k$ denotes
the $k$th window in the anomaly-score sequence shown in
Fig.~\ref{fig:pipeline}. The student encoder $E_S$ and decoder
$D_S$ produce $\widehat{\mathbf{x}}_S=D_S(E_S(\mathbf{x}))$.

The window represents $N/f_s$ seconds of vibration data. Fixed-size
windows provide a common input shape for the teacher and student,
while preprocessing standardizes the waveform amplitudes using only
the corresponding training partition. The student encoder converts
an input window into a latent representation; its decoder maps that
representation back to the signal domain. The reconstructed signal
is denoted by $\widehat{\mathbf{x}}_S$.
The mean squared reconstruction error is
\begin{equation}
 e_S(\mathbf{x})=\frac{1}{N}
 \|\mathbf{x}-\widehat{\mathbf{x}}_S\|_2^2,
 \label{eq:score}
\end{equation}
where $\|\cdot\|_2$ denotes the Euclidean norm. The student is
trained on healthy-proxy windows. Let $\tau$ denote the model-specific anomaly
threshold. Window $k$ is classified as anomalous
when $e_S(\mathbf{x}_k)>\tau$.
The threshold is the 99th percentile of reconstruction errors
from a separate healthy-proxy calibration subset, using linear
interpolation. Test-bearing labels do not determine $\tau$.

A healthy-trained AE generally yields lower errors
on familiar vibration patterns. However, these
scores do not identify physical fault onset, and
binary decisions depend on calibration.
The same calibration rule applies to all methods.

\vspace{-0.1in}
\subsection{Temporally Averaged Feature Distillation}
\label{subsec:fkd}
Let $E_T$ and $D_T$ denote the teacher encoder and decoder,
respectively. The pretrained teacher is frozen during student training.

For completeness, the teacher reconstructed signal can be expressed
as $\widehat{\mathbf{x}}_T=D_T(E_T(\mathbf{x}))$. Unlike the student
reconstruction, the teacher reconstruction is not required to evaluate
the student-only anomaly score at inference. The teacher contributes
through a selected intermediate representation rather than by
averaging its predictions with those of the student.
 For sample index $i\in\{1,\ldots,B\}$ in a minibatch of $B$ vibration windows,
let $\mathbf{F}_T(\mathbf{x}_i)$ and $\mathbf{F}_S(\mathbf{x}_i)$
denote selected encoder feature tensors of the teacher and student.
In the controlled implementation, the selected tensors have compatible
dimensions $C\times L'$, where $C$ is the number of feature channels
and $L'$ is the temporal feature length. Their temporal means are
$C$-dimensional vectors. Define the channel-wise
temporal means by
$\overline{\mathbf f}_{q}(\mathbf{x}_i)
=(1/L')\sum_{t=1}^{L'}\mathbf{F}_{q}(\mathbf{x}_i)_{:,t}$,
where subscripts $T$ and $S$ identify teacher and student,
$q\in\{T,S\}$ selects either network, and $t$ indexes
the $L'$ temporal feature positions. The notation
$[:,t]$ selects all feature channels at temporal position $t$.
The feature-matching loss is
\begin{equation}
\mathcal{L}_{\mathrm{feat}}=\frac{1}{BC}
 \sum_{i=1}^{B}\left\|
 \overline{\mathbf f}_{T}(\mathbf{x}_i)-
 \overline{\mathbf f}_{S}(\mathbf{x}_i)
 \right\|_2^2.
\label{eq:feature}
\end{equation}
In the controlled evaluation, all three teachers and
the student produce selected feature tensors with
$C=24$ and $L'=40$. Temporal averaging along the
feature-length dimension yields $C$-dimensional
vectors, which are matched using mean squared error
without projection or reshaping. This common
alignment protocol preserves channel-level
responses while discarding temporal locations
within each window.

The student reconstruction loss is
$\mathcal{L}_{\mathrm{rec}}=(1/B)\sum_{i=1}^{B}e_S(\mathbf{x}_i)$.
Both reconstruction and feature objectives use mean reduction over
their respective elements: sample positions for reconstruction and
feature channels after temporal averaging for matching.
The combined training objective is
\begin{equation}
\mathcal{L}_{\mathrm{FKD}}
=(1-\beta)\mathcal{L}_{\mathrm{rec}}
+\beta\mathcal{L}_{\mathrm{feat}},
\label{eq:loss}
\end{equation}
where $\beta\in[0,1]$ controls feature supervision. The main experiments use $\beta=0$ for standalone
training and $\beta=0.75$ for FKD. A separate
CNN-teacher ablation evaluates
$\beta\in\{0,0.25,0.5,0.75,1\}$ under the
same training and evaluation protocol.

At $\beta=0$, training uses only reconstruction
loss; at $\beta=1$, feature matching provides
no direct reconstruction supervision.
The relative influence of the two losses also
depends on their numerical scales.
All trained students retain the same inference
architecture and parameter count.

\section{Experimental Results}
\label{sec:experiments}

\subsection{Dataset and Controlled Experimental Setup}
\label{subsec:setup}
The PRONOSTIA bearing run-to-failure dataset
~\cite{Nectoux2012PRONOSTIA} provides vibration
measurements under three operating conditions:
1800~rpm/4000~N, 1650~rpm/4200~N, and
1500~rpm/5000~N.

Unlike remaining useful life estimation, the present task assigns
binary proxy labels to windows from early and late portions of each
record. Results should thus be interpreted as early/late-life anomaly
separation and not as a validated estimate of failure time. The
dataset has three operating conditions, which also provide a natural
way to examine performance across bearings with different running
conditions.
Six bearings were organized into two bearing-disjoint folds.
Fold A trains and calibrates on Bearing1\_1, Bearing2\_1, and
Bearing3\_1 and tests on the corresponding \_2 bearings; Fold B
reverses the two sets. Each recording yields two non-overlapping
windows of $N=1000$ horizontal-acceleration samples at
$f_s=25.6$~kHz. The first 20\% of source recordings form the
healthy-proxy pool; 80\% of that pool is used for training and
the rest for calibration. In each test bearing, the first 20\%
and last 10\% provide healthy and anomalous proxy labels,
respectively; the middle 70\% is excluded from classification
metrics. These labels are not independently verified fault-onset
times. Input windows are standardized using the training-set
mean and standard deviation only.

For Fold A, the training/calibration partitions contain 1,350/340
windows; the three test bearings contain 6,610 total windows, of which
1,978 are labeled for binary evaluation. For Fold B, the corresponding
numbers are 1,054/266 training/calibration windows and 8,458 total
test windows, with 2,534 labeled. There is no overlap in bearing
identities between training/calibration and testing within either fold.
Each test bearing is normalized with the mean and standard deviation
computed on its fold's training windows; neither its late-life labels
nor its full-record extrema are used to set the scaling parameters.

All methods use the same reconstructed two-layer convolutional
neural network autoencoder (CNN-AE) student with 2,841 trainable
parameters. Three fixed teachers are considered: a four-layer
CNN-AE, a residual network autoencoder (ResNet-AE), and a
depthwise-separable convolutional neural network autoencoder
(DSCNN-AE). Student training uses AdamW for 150 epochs,
learning rate $10^{-3}$, batch size 64, weight decay $10^{-2}$,
optimizer coefficients $(0.99,0.999)$, and no learning-rate
scheduler. Within each fold, all methods use matched student
initializations and data-shuffle seeds 42, 43, and 44; each
teacher is fixed at seed 42. The final epoch is evaluated.

This design avoids allocating a larger optimization budget to the
FKD-trained student. The reconstruction-only student trained
without FKD is denoted as No-FKD. The same compact architecture
is used for every No-FKD and FKD run, and only offline supervision
differs. Model
selection uses the predetermined final epoch, rather than choosing
a test-accuracy-optimal checkpoint. These controls make the comparison
more directly attributable to the learning objective, although they
do not eliminate possible differences due to teacher pretraining or
feature-loss magnitude.

The controlled evaluation uses consistent model
architectures, data partitions, and training
procedures across all methods. Archived window-level
scores and model-specific calibration thresholds
permit independent recomputation of the reported
metrics, including bearing-wise and pooled results.
Thresholds follow Section~\ref{subsec:anomaly_scoring}.

\subsection{Bearing-Disjoint Detection Performance}
\label{subsec:performance}
Table~\ref{tab:detection_results} reports mean performance over
three student seeds, with each fold evaluated independently.
Classification accuracy (ACC), recall, and the F1 score
(harmonic mean of precision and recall) use calibrated binary
predictions; the area under the receiver operating characteristic
curve (AUROC) and average precision (AP) use continuous
reconstruction scores. AP is the discrete average precision,
not trapezoidal precision--recall area. Metrics are calculated
by pooling labeled windows within each fold rather than
averaging per-bearing metrics.

In Fold A, the principal difficulty is missed anomalies rather than
excessive false alarms: the No-FKD model has a mean precision of
98.13\% but a recall of 34.14\%, whereas CNN-FKD reaches 99.60\%
precision and 38.04\% recall. In Fold B, CNN-FKD obtains 94.42\%
precision and 92.77\% recall, compared with 95.48\% and 73.74\%
for No-FKD. Therefore, recall and F1 reveal changes in detection
behavior that cannot be inferred from ACC alone.

\begin{table}[t]
\centering
\caption{Bearing-disjoint detection performance (\%; means over
three student seeds).}
\label{tab:detection_results}
\begingroup
\scriptsize
\setlength{\tabcolsep}{2.2pt}
\renewcommand{\arraystretch}{1.08}
\begin{tabular}{@{}lccccc@{}}
\toprule
Method & ACC & Recall & F1 & AUROC & AP \\
\midrule
\multicolumn{6}{l}{\textit{Fold A}}\\
No-FKD & 77.87 & 34.14 & 50.63 & 96.10 & 92.60 \\
CNN-FKD & \textbf{79.34} & \textbf{38.04} & \textbf{55.06} & 95.22 & 91.98 \\
ResNet-FKD & 78.87 & 36.63 & 53.55 & 97.74 & 95.46 \\
DSCNN-FKD & 78.92 & 36.78 & 53.72 & \textbf{98.43} & \textbf{96.77} \\
\midrule
\multicolumn{6}{l}{\textit{Fold B}}\\
No-FKD & 90.03 & 73.74 & 82.15 & 93.28 & 93.42 \\
CNN-FKD & \textbf{95.76} & \textbf{92.77} & \textbf{93.59} & 93.43 & \textbf{95.34} \\
ResNet-FKD & 95.47 & 92.69 & 93.17 & \textbf{93.58} & 95.21 \\
DSCNN-FKD & 90.21 & 77.65 & 84.07 & 92.78 & 91.96 \\
\bottomrule
\end{tabular}
\endgroup
\vspace{-0.2in}
\end{table}

Relative to No-FKD, CNN-FKD improves ACC by 1.47 percentage
points and F1 by 4.43 points in Fold A, and ACC by 5.73
points and F1 by 11.44 points in Fold B. 
CNN-FKD does not
achieve the best AUROC or AP in Fold A; DSCNN-FKD attains
98.43\% AUROC and 96.77\% AP. These observations indicate
that accuracy at a calibrated threshold and ranking quality
need not improve together.

The other two teacher architectures provide additional evidence of
this metric dependence. In Fold A, ResNet-FKD and DSCNN-FKD yield
F1 values of 53.55\% and 53.72\%, respectively; both exceed the
No-FKD value but remain below CNN-FKD. Conversely, DSCNN-FKD yields
the strongest threshold-independent discrimination, despite not
producing the highest recall at the fixed threshold. In Fold B,
ResNet-FKD reaches 95.47\% ACC and 93.17\% F1, close to CNN-FKD,
whereas DSCNN-FKD reaches only 90.21\% ACC and 84.07\% F1.
Thus, the highest-performing teacher depends on the fold and on
whether the objective is calibrated alarm detection or score ranking.

We evaluate five distillation weights
($\beta=0,0.25,0.5,0.75,1$) using the CNN
teacher under identical folds, seeds, and
training budgets. In Fold A, $\beta=0.25$ achieves
97.05\% AUROC and 55.43\% F1, whereas
$\beta=1$ yields 66.77\% AUROC despite
57.31\% F1. In Fold B, $\beta=0.75$
achieves 93.59\% F1, while $\beta=0.25$
attains the highest AUROC of 93.56\%.
These results demonstrate that the preferred
distillation weight depends on the evaluation
metric and test fold.

\begin{figure}[t]
\centering
\includegraphics[width=.83\columnwidth]
{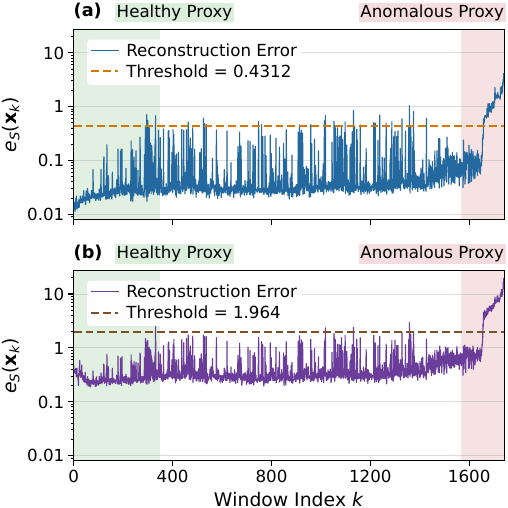}
\caption{Window-wise reconstruction errors on
Bearing1\_2 in Fold A (student seed 42):
(a) standalone CNN-AE and (b) FKD-trained CNN-AE.
Dashed lines indicate model-specific calibration
thresholds. Shaded regions denote healthy and
anomalous proxies.}
\label{fig:reconstruction_error}
\vspace{-0.1in}
\end{figure}

Fig.~\ref{fig:reconstruction_error} illustrates the different
reconstruction-score scales and thresholds of the two
students on the same test-bearing dataset. An increased absolute
reconstruction error is not itself evidence of stronger
detection; performance must be compared using the calibrated
decisions and ranking metrics in Table~\ref{tab:detection_results}.

The different calibration thresholds reflect model-dependent reconstruction-score scales,
rather than directly indicating detection sensitivity.
The logarithmic axis highlights low-error windows
alongside late-life high-error regions.

\subsection{Bearing-Specific Behavior and Calibration}
\label{subsec:bearingwise}
The fold-level metrics conceal substantial
bearing-specific variation. On Bearing3\_2 in Fold A,
CNN-FKD achieves 11.55\% recall despite 98.22\%
AUROC, indicating poor detection at the calibrated
threshold. On Bearing3\_1 in Fold B, its F1 improves
from 47.48\% to 57.60\%, whereas AUROC decreases
from 98.88\% to 59.20\%. Furthermore, No-FKD
outperforms CNN-FKD in F1 on Bearing2\_1
(91.28\% versus 88.76\%). Independent score verification confirmed the
Bearing3\_1 results. The observed overlap between
healthy and anomalous reconstruction-error
distributions explains the degraded ranking
performance despite improved threshold-based F1.
These findings highlight bearing-dependent
sensitivity to score calibration and teacher
supervision.

\subsection{Model Size and Evaluation Scope}
\label{subsec:complexity}
Table~\ref{tab:model_complexity} compares parameter
counts and estimated computational complexity for
the common student and three teacher architectures.
All results correspond to a 1000-sample input window
and include the encoder and decoder. Trainable parameters exclude non-parameter buffers.
Multiply-accumulate operations (MACs) count
convolution computations. Floating-point operations
(FLOPs) additionally include specified element-wise
operations.
FLOPs are estimated using two operations per
convolution MAC, plus specified element-wise
operations.
MFLOPs denotes millions of FLOPs.

\begin{table}[t]
\centering
\caption{Model complexity per 1000-sample input
window (encoder and decoder).}
\label{tab:model_complexity}
\begingroup
\scriptsize
\setlength{\tabcolsep}{3pt}
\renewcommand{\arraystretch}{1.08}
\begin{tabular}{@{}lrrr@{}}
\toprule
Model & Params. & MACs & MFLOPs \\
\midrule
Student CNN-AE & 2,841 & 129,920 & 0.265 \\
CNN-AE Teacher & 6,745 & 344,960 & 0.700 \\
ResNet-AE Teacher & 8,145 & 409,920 & 0.838 \\
DSCNN-AE Teacher & 5,593 & 280,960 & 0.580 \\
\bottomrule
\end{tabular}
\endgroup
\vspace{-0.1in}
\end{table}

The student has 57.9\% fewer parameters and
approximately 62.2\% fewer FLOPs than the CNN-AE
teacher. Its estimated computation is only
0.265 MFLOPs per vibration window. All No-FKD
and FKD students share this inference complexity,
since teacher supervision is used only offline.
Thus, FKD can improve anomaly detection without
increasing the deployed student model size or
forward-pass arithmetic cost.

The evaluation is limited to two bearing-disjoint
folds and three student seeds, with one fixed
teacher per architecture and fold. Although model
complexity is quantified analytically, inference
latency and power consumption on resource-constrained
hardware remain to be evaluated.
Broader validation across independent datasets,
teacher initializations, and deployment hardware
remains necessary.

\vspace{-0.1in}
\section{Conclusion}
\label{sec:conclusion}
This letter examined temporally averaged feature-based knowledge
distillation for reconstruction-based bearing anomaly detection.
A pretrained teacher guided a common 2,841-parameter student,
while deployment required only the student reconstruction path.
Two reciprocal bearing-disjoint folds and matched student training
budgets were used to compare standalone and distilled models.
Bearing-disjoint, matched-budget experiments show that a
CNN-AE teacher improves calibrated F1 from 50.63\% to
55.06\% in Fold A and from 82.15\% to 93.59\% in Fold B.
Teacher comparisons and additional AUROC/AP measurements revealed
metric- and bearing-dependent outcomes. In particular, some test
bearings exhibit high anomaly-ranking quality but low calibrated
recall, while another shows deterioration in AUROC despite improved
F1. The study therefore supports a conditional advantage of FKD
rather than a universal improvement. The relationship between teacher quality, temporally pooled
representations, and score calibration requires more systematic
analysis. Future work will examine score calibration,
feature-loss scaling, and runtime complexity on matched
hardware and test conditions.

\vspace{-0.1in}

\end{document}